\documentclass[twocolumn,showpacs,preprintnumbers,amsmath,amssym,article]{revtex4}
\usepackage{mathrsfs}
\usepackage{dcolumn}
\usepackage{bm}
\usepackage{graphicx}

\begin{document}

\title{Generalized geometric phase of an arbitrary exact quantum state}
\author{Kuo Hai,\footnote{ron.khai@gmail.com} \ Qiong Chen,\footnote{41709669@qq.com}  \ Yunrong Luo, \ Wenhua Hai\footnote{whhai2005@aliyun.com}}
\affiliation{Department of Physics and Key Laboratory of Low-dimensional Quantum Structures and Quantum Control of Ministry
of Education, Hunan Normal University, Changsha 410081, China}

\begin{abstract}

We suggest a natural definition of the generalized geometric phase $\beta_g$ of an arbitrary exact quantum state by using the expected total phase and the familiar dynamical phase. Combining their time evolution equation with the direct relation between expected energy and phase derivative, we get an unusual expression of the $\beta_g$ with evident gauge invariance. We demonstrate that in the cyclic-evolution case, $\beta_g$ and AA(Aharonov-Anandan) geometric phase correspond to the equivalent connection 1-forms differing by a differential of periodic function and to the same curvature 2-form in parameter space. Applying the calculational expression of $\beta_g$ to an ac driven charged particle system reveals the close analogies to differential geometry. The local properties of $\beta_g$ in parameter space are illustrated numerically, visually elucidating the manipulation roles of driving parameters and initial constants to the cyclic and noncyclic evolutions. Under the adiabatic conditions, the exact $\beta_g$ leads to an adiabatic approximate geometric phase highly consistent with the Berry phase. For the noncyclic evolution of the exact states, we show the existence of discrete path-dependent geometric phases in the semiclassical phase space. Therefore, the generalized geometric phase can play a role of known geometric phases, and also possess some new applicability. Several obvious examples on such applicability are discussed simply.

\end{abstract}


\maketitle

Many observable quantum effects are associated with the expectation values of physical quantities, while quantum phase is one of the most important physical quantities \cite{Dirac}. However, the expectation value of a quantum phase so far has not been directly corresponded to a befitting physical effect. It is worth noting that the separation of quantum phase was found to be physically meaning, and an important kind of such separated phases is the dynamical and geometric phases. For a time-periodic Hamiltonian the previous reporting separated phases generally are the expectation values of energy operator in the total state and in its periodic part, respectively \cite{XiaoD,Zhang2023,AharonovAnandan1987}. The expected energy of any Hermitian system should be real that leads to its expression in terms of the quantum phase \cite{Hai2005}. Such expression will be applied \emph{to give the physical meaning to the expected quantum phase and the generalized geometric phase}.

Geometric phase has many important effects on the physical properties of quantum systems \cite{XiaoD,Zhang2023,Gao2026,LiuXY}, although its derivation is somewhat complicated and even controversial \cite{LiHZ,LiHZ2002}. Pancharatnam first pioneered geometric phase in the investigation of optical interference \cite{Pancharatnam1956}. Berry rediscovered it for adiabatic quantum evolution and Simon interpreted the Berry phase as holonomy \cite{Berry1984,Simon1983}. The Aharonov--Anandan formulation removed the adiabatic requirement for cyclic evolution \cite{AharonovAnandan1987}. Experiments have measured geometric phases in superconducting oscillators and interacting spins \cite{Pechal2012,Zhou2016}, as well as their spatial variation in structured optical fields \cite{Si2017}. The topological property of the geometric phase makes that the corresponding phase gate changes only the phase of the physical qubits so offer potential practical advantages \cite{Leibfried2003}. The adiabatic geometric quantum computation with intrinsic robustness have been investigated in depth \cite{DuanLM,WuLA,SunXY}. To reduce the operation errors and fit the short operating time, quantum computation based on the nonadiabatic geometric phase was proposed \cite{Zhang2023,Xu2022,Wang2001,Zhu2002} and experimentally implemented in different quantum systems \cite{XuY2020,Zu2014,Feng2013}. The geometric phase was also extended to open paths in parameter space allowed noncyclic quantum evolution to be treated \cite{SamuelBhandari1988,MostafazadehA,KultD}. Application to robust quantum computation based on the noncyclic geometric phase has also been put forward \cite{Wang2009}. Some geometric phases of the exact special solutions to the Schr\"odinger equation have been analyzed with different examples \cite{AharonovAnandan1987,Zeng1995,LiuJ1998}. Notice that in the previous derivations of the Berry phases and/or Berry connection, the adiabatic approximation and/or the first-order perturbation are adopted \cite{Berry1984,Simon1983,XiaoD,Gao2026}. \emph{An exact geometric phase containing these approximate results under the similar approximation conditions will be quite interesting}.

According to the Schr\"odinger equation for a spatiotemporal dependent Hamiltonian $H(x,t)$, the previous works \cite{Hai2005,Lu2006,Chen2010,HaiK2020} have noticed the relation between the expected energy and the quantum phase,
\begin{eqnarray}
E(t)=\langle\psi(x,t)| i\partial_t\psi(x,t) \rangle =-\langle\psi| [\partial_t\Theta(x,t)]|\psi \rangle.
\end{eqnarray}
Here $\psi(x,t)=R(x,t)e^{i\Theta(x,t)}$ is an exact quantum state with $R(x,t)$ and $\Theta(x,t)$ being the real modulus and phase. Given the relation (1), the present Letter aims at giving physical meaning of the expected phase $\langle\psi| \Theta(x,t)\psi\rangle $, by using the generalized geometric phase $\beta_g$. Firstly, we define the $\beta_g$ through the expected phase and the familiar dynamical phase that leads to an unusual expression of $\beta_g$ from which the gauge invariance can be seen easily. It is demonstrated that in the cyclic-evolution case, $\beta_g$ and AA(Aharonov-Anandan) geometric phase correspond to two equivalent connection 1-forms \cite{CurtisWD,Rasband} differing by a differential of periodic function. Therefore, they correspond to the same curvature 2-form and describe the same globality and not exactly the same locality in the parameter space. We also discuss the feature of the exact $\beta_g$ under the adiabatic conditions, and prove the highly consistent with the the adiabatic approximate Berry phase. Therefore, \emph{the generalized geometric phase not only can play a role of known geometric phases but also includes some new features and applicability}. Applying $\beta_g$'s calculational simple expression to an ac driven and harmonically trapped charged-particle system reveals the close analogies to differential geometry, e.g. direct connections of the $\beta_g$ with the Poincar\'e integral invariant and the curvature 2-form \cite{Rasband}. The local properties of $\beta_g$ in parameter space are illustrated numerically, visually elucidating the topology. The manipulation role of driving parameters to the cyclic and noncyclic evolutions are shown. For the noncyclic evolution cases, we demonstrate the existence of discrete closed-paths in semiclassical phase space and discuss the related geometric phase effects on the quantum logical operation. Some obvious examples on the possible applications of the generalized geometric phase are discussed simply.

Let's start from the basic definition of the generalized geometric phase.

\textbf{Definition} Setting $\Theta$ and $E$ as the total phase and the expected energy, the generalized geometric phase $\beta_g$ obeys the definition formula
\begin{eqnarray}
\dot\beta_g(t)&=&\frac {d}{dt}\langle\psi|\Theta(x,t)\psi\rangle-\dot\beta_d(t), \nonumber\\
\beta_d(t)&=&-\int E(t)dt=\int\langle\psi|(\partial_t\Theta) |\psi\rangle dt,
\end{eqnarray}
where $\beta_d(t)$ is the familiar dynamical phase \cite{AharonovAnandan1987}. By the generalized we mean that such a geometric phase does not depend on any specific Hamiltonian and has not any restriction on whether adiabatic or cyclic, so \emph{it is valid for different evolutions of arbitrary quantum systems}. The integral to Eq. (2) gives the relation $\langle\psi|\Theta(x,t)\psi\rangle=\beta_g(t)+\beta_d(t)+$Constant which can describe observable effect of the expected quantum phase, because of the observable geometric phases \cite{AharonovAnandan1987}.

In the cyclic-evolution case, it is interesting to make a comparison between $\beta_g$ and the AA geometric phase $\beta_A$. In Ref. \cite{AharonovAnandan1987}, the authors defined a time-dependent geometric phase $\beta_A(t)$ and the path C-dependent one $\beta_A^C$, which satisfy the equations \cite{AharonovAnandan1987}
\begin{eqnarray}
\dot\beta_A(t)&=&\dot f(t)-\dot\beta_d(t),  \nonumber  \\
\beta_A^C&=&\int_0^{\tau}\langle\tilde{\psi}| i\partial_t\tilde{\psi} \rangle dt=-\int_0^{\tau}\langle\tilde{\psi}|(\partial_t\tilde{\Theta})|\tilde{\psi} \rangle dt.
\end{eqnarray}
Here $|\tilde{\psi} \rangle$ obeys $|\tilde{\psi}(t)\rangle=e^{-if(t)}|\psi(t)\rangle$ and $|\tilde{\psi}(\tau)\rangle=|\tilde{\psi}(0)\rangle$. In the coordinate representation, it becomes $\langle x|\tilde{\psi}\rangle=e^{-if(t)}\langle x|\psi\rangle=\tilde{\psi}(x,t)=R(x,t)e^{i\tilde{\Theta}(x,t)}$. The periodicity of $|\tilde{\psi}(t)\rangle$ means the periodic phase $\tilde{\Theta}(x,t)=\Theta(x,t)-f(t)$ with period $\tau$ of $H(x,t)$, where $f(t)$ is aperiodic part of the total phase $\Theta$. Thus we have the state of Eq. (1) as $\psi(x,t)=\langle x|\psi(t)\rangle=e^{if(t)}\tilde{\psi}(x,t)$ such that $\psi(x,\tau)=\psi(x,0)e^{i[f(\tau)-f(0)]}$ with $\psi(x,0)$ being the cyclic initial state. From Eqs. (2) and (3) we have the differential difference $d\beta_g-d\beta_A=d\langle \Theta\rangle-df=d\langle \tilde{\Theta}\rangle$ with $\langle \tilde{\Theta}\rangle=F(t)$ being the periodic part of expected total phase. Therefore, $d\beta_g$ and $d\beta_A$ can be corresponded to two equivalent differential 1-forms \cite{Rasband,CurtisWD}, $\omega_g^1$ and $\omega_A^1$ with the exterior derivative $\textbf{d} F(t)=\omega_g^1-\omega_A^1$. They possess the same integral value along a closed curve $C$ on parameter space during a period $\tau$ of $F(t)$, namely the path-dependent geometric phase $\beta_g^C=\beta_g(\tau)-\beta_g(0)=\beta_A^C$. A differential 1-form is a geometric object, which has intrinsic meaning independent of any coordinate system. Obviously, as an important difference between $\omega_g^1$ and $\omega_A^1$, the nonzero $\textbf{d} F(t)$ can lead $\omega_g^1$ to gauge independent although $\omega_A^1$ is gauge dependent \cite{XiaoD,Zhang2023}. However, they correspond to the same gauge-independent curvature 2-form $\gamma=\textbf{d}\omega_g^1=\textbf{d}\omega_A^1$. Note that an exterior derivative $\textbf{d}$ on any function $F$, obeys $\textbf{d}(\textbf{d}F)=0$.

The explicit form of the generalized geometric phase depend on the physical model. Now we consider the spatiotemporal dependent and variable-separate (3+1)-dimensional Hamiltonian system
\begin{eqnarray}
H(\vec p,\vec x,t)&=&\sum_{k=1}^3 H_k,\ \  H_k=\frac 1 2 p_k^2+V_k[x_k,\mathscr {E}_k(t)],  \\
\psi(\vec x,t)&=&\prod_{k=1}^3 \psi_k(x_k,t), \ \ i \partial_t \psi_k =H_k \psi_k
\end{eqnarray}
for $k=1,2,3$, where we have set $(x_1,x_2,x_3)=(x,y,z),\ (p_1,p_2,p_3)=-i(\partial_x,\partial_y,\partial_z)$. The potential $V_k$ may be an arbitrary function of $x_k$ and depends on time through the time-dependent parameter denoted by $\mathscr {E}_k(t)$. Mathematically, the partial differential equation (5) has some exact complete solutions with arbitrary constants determined by the initial and bounded conditions. We write the exact complete solution in the form
\begin{eqnarray}
\psi_{n_k}(x_k,t)=R_{n_k}(x_k,t)e^{i\Theta_{n_k}(x_k,t)},
\end{eqnarray}
where $R_{n_k}(x,t)$ and $\Theta_{n_k}(x,t)$ mean the modulus and phase with quantum number $n_k$ being a set of integers.

We are interested in the time evolution of the expected total phase
$\langle\Theta_{n_k}\rangle=\langle\psi_{n_k}(x_k,t)| \Theta_{n_k}(x_k,t)\psi_{n_k}(x_k,t) \rangle$, which obeys the well known equation \cite{Ehrenfest}
\begin{eqnarray}
\frac {d\langle\Theta_{n_k}\rangle}{dt}=-i \langle[\Theta_{n_k},H_k]\rangle+\langle(\partial_t\Theta_{n_k})\rangle.
\end{eqnarray}
Combining Eq. (7) with Eq. (2), we obtain \emph{the generalized geometric phase}
\begin{eqnarray}
\beta_{gk}(t)=-i\int \langle[\Theta_{n_k},H_k]\rangle dt.
\end{eqnarray}
From this unusual expression one can see its gauge invariance immediately. By a gauge transformation of the state (6), $\psi_{n_k}\to \psi^{\prime}_{n_k}=e^{i\chi_{n_k}[\mathscr {E}_k(t)]}\psi_{n_k}$, we mean $\Theta_{n_k}\to \Theta^{\prime}_{n_k}=\Theta_{n_k}+\chi_{n_k}[\mathscr {E}_k(t)]$, where $\chi_{n_k}[\mathscr {E}_k(t)]$ is a space-independent function. This phase transformation does not change the geometric phase $\beta_{gk}(t)$, because of the commutation relation $[\chi_{n_k},H_k]=0$. Substituting Eq. (4) into Eq. (8) yields the direct relation between $\beta_{gk}$ and $\partial_{x_k}\Theta_{n_k}$
\begin{eqnarray}
\beta_{gk}(t)=\int \langle(\partial_{x_k}\Theta_{n_k})p_k\rangle dt= \int \langle(\partial_{x_k}\Theta_{n_k})^2\rangle dt,
\end{eqnarray}
which depends on only the space-dependent part of $\Theta_{n_k}(x_k,t)$. In the calculation, the imaginary term of Eq. (9) is omitted, because of the reality of $\beta_{gk}$.

We consider the quadric-form potential function of Eq. (4) as an example, namely \cite{Lu2006}
\begin{eqnarray}
H_k(p_k,x_k,t)=\frac 1 2 p_k^2+\frac 1 2 x_k^2+\mathscr {E}_k(t) x_k,
\end{eqnarray}
where $\mathscr {E}_k(t)=\mathscr {E}_k^0+\mathscr {E}_k^1\cos(\Omega t)$. Such a potential governs an ac driven and harmonically trapped charged particle system with trap frequency $\omega\ (=1)$, driving frequency $\Omega$ and electric strength parameters $\mathscr {E}_k^0$ and $\mathscr {E}_k^1$.
Here the natural unit with $m=\hbar=\omega=1$ has been adopted such that all the quantities in this paper are dimensionless. The dimensionless time, space and driving frequency mean their units being $\omega^{-1},\ \sqrt{\hbar/(m\omega)}$ and $\omega$, respectively. Applying Eq. (10) to the time-dependent Sch\"odinger equation (6), we previously get \emph{a set of orthonormalized complete solutions} \cite{Lu2006}
\begin{widetext}
\begin{eqnarray}
\psi_{n_k}(x_k,t)&=&R_{n_k}(x_k,t)e^{i\Theta_{n_k}(x_k,t)}=e^{if(t)}\tilde{\psi}_{n_k}(x_k,t), \nonumber\\
R_{n_k}(\xi_k,t)&=&\Big(\frac{\sqrt{c_0}}{\sqrt{\pi}2^{{n_k}}{n_k}!\rho(t)}\Big)^{\frac{1}{2}}H_{n_k}(\xi_k)\exp\Big(-\frac{1}{2}
\xi_k^2\Big),  \ \ \  \xi_k=\frac{\sqrt{c_0}}{\rho(t)}x_k-\frac{b^{\prime}(t)\rho(t)}{\sqrt{c_0}}, \nonumber\\
\Theta_{n_k}(x_k,t)&=&-\Big(\frac{1}{2}+{n_k}\Big)\theta+b^{\prime\prime}x_k+\frac{\dot{\rho}}
{2\rho}x_k^2+\frac{1}{2}\int(b^{\prime 2}-b^{\prime\prime 2})dt
=\tilde{\Theta}_{n_k}(x_k,t)+f(t)
\end{eqnarray}
for $n_k=0,1,2,\cdots$ and $\dot\rho=d\rho/dt$. Here $H_{n_k}(\xi_k)$ denotes the Hermite polynomial of spatiotemporal variable $\xi_k(x_k,t)$, $f(t)$ is the aperiodic and space-independent phase, and functions $\rho, \theta, b^{\prime}$ and $b^{\prime\prime}$ take the forms
\begin{eqnarray}
\rho(t)&=&\sqrt{\varphi_1^2+\varphi_2^2}, \ \
\theta(t)=\arctan\Big(\frac{\varphi_1}{\varphi_2}\Big), \ \ \varphi_1=A\cos(t+\alpha_1), \ \ \varphi_2=B\cos(t+\alpha_2); \nonumber\\
b^{\prime}(t)&=&\frac{1}{\rho^2}\Big[\varphi_1(t)\int
\mathscr {E}_k(t)\varphi_2(t)d t-\varphi_2(t)\int \mathscr {E}_k(t)\varphi_1(t)dt+b_0^{\prime}\varphi_1(t)+b_0^{\prime\prime}\varphi_2(t)\Big], \nonumber\\
b^{\prime\prime}(t)&=&\frac{1}{\rho^2}\Big[-\varphi_1(t) \int\mathscr {E}_k(t)
\varphi_1(t)d t-\varphi_2(t)\int \mathscr {E}_k(t)\varphi_2(t)d
t+b_0^{\prime\prime}\varphi_1(t)-b_0^{\prime}\varphi_2(t)\Big].
\end{eqnarray}
\end{widetext}
The arbitrary constants $A, B,\alpha_1, \alpha_2, b_0^{\prime\prime}, b_0^{\prime}$ and $c_0=\varphi_2\dot\varphi_1-\varphi_1\dot\varphi_2=AB\sin(\alpha_1-\alpha_2)$ can be determined by the form of the initial state. In order to keep the linearly independence between $\varphi_1$ and $\varphi_2$, we need $\alpha_1\ne \alpha_2$ at any case. The solutions of Eq. (11) are a set of generalized coherent states which contains the common coherent state $\psi_0(x_k,t)$, and can be adopted as a set of orthonormalized basic vectors to expand the general solution of the similar harmonically trapped particle system.

Given Eq. (11), the property of the Hermitian polynomial implies that the probability density $|R_{n_k}(\xi_k,t)|^2$ describes the wave-packet trains consisting of $n+1$ packets, since it is proportional to the function $|H_{n_k}(\xi_k,t)|^2$. By using Eqs. (12) and (7), from $\xi_k^c(x_k,t)=0$ we have the center orbit of
the wave-packet trains, $x^c_k=c_0^{-1}b^{\prime}(t)\rho^2(t)$ which just equates the expected coordinate $x^q_k$. While application of the Ehrenfest theorem \cite{Zeng2000,Ehrenfest} means that the expected coordinate $x^q_k$ and momentum $p^q_k$ obey the classical canonical equations associated with Hamiltonian (10), so they agree with the traditional semiclassical-coordinate $x^c_k$ and -momentum $p^c_k$ of the corresponding quasiparticle of the wave-packet, respectively \cite{Lu2006}
\begin{eqnarray}
x^q_k&=&\langle x_k\rangle=x^c_k=c_0^{-1}b^{\prime}(t)\rho^2(t),   \nonumber\\
p^q_k&=&\langle p_k\rangle=\dot{x}^q_k=p^c_k=\dot{x}^c_k=b^{\prime\prime}(t)+\frac{\dot{\rho}}{\rho}x_k^c.
\end{eqnarray}
These quantum-expected or the canonical variables of semiclassical phase space can be employed to describe the generalized geometric phase. From the form of the space-time variable $\xi_k$ we know that width and height of the wave packets are proportional to $\rho(t)$ and $\rho^{-1}(t)$, respectively. That is, the deformations of wave packets are described by the function $\rho(t)$ with period $\omega (=1)$ of trap field. By using the state-dependent force \cite{Leibfried2003} or other methods, one can prevent the deformation and prepare the initial state with $\rho(t)=\rho(0)=A=\sqrt {c_0}$ for the initial constants $A=B, \alpha_2=0, \alpha_1=\pi/2$ in Eq. (12). The similar control to the center position $x^c_k$ and momentum $p^c_k$ of the wave-packet trains can determine the initial constants $b_0^{\prime\prime}, b_0^{\prime}$, according to Eqs. (12) and (13). While these initial constants can produce effect to the generalized geometric phase as follows.

Inserting Eq. (11) into (9), we get the geometric phase as a function of time,
\begin{eqnarray}
\beta_{gk}(t)&=& \int \Big\langle\Big(b^{\prime\prime}+\frac{\dot{\rho}}{\rho}x_k\Big)^2\Big\rangle dt   \nonumber\\
&=&\int \Big[p_k^{c\ 2}+\frac{\dot{\rho}^2}{c_0}\Big(n_k+\frac 1 2\Big)\Big]dt.
\end{eqnarray}
For the cyclic evolution, the path-dependent geometric phase can be written in terms of the canonical variables $(p_k^c,x_k^c,t)$ of semiclassical extended phase space and the corresponding differential 1-form
\begin{eqnarray}
\beta_{gk}^{C_k}=\oint_{C_k} \omega_{gk}^1 =\oint_{C_k}\Big[p_k^c\, \textbf{d}x_k^c+\frac{\dot{\rho}^2}{c_0}\Big(n_k+\frac 1 2\Big)\, \textbf{d}t\Big].
\end{eqnarray}
Here $C_k$ is a closed curve in the semiclassical phase space associated with the total period $\tau$ of $x_k^c(t)$ for the time interval \cite{Berry1984,Simon1983} $t\in [0, \tau]$. Let curve $C_k$ swept in time as the system evolves to create a tube in phase space with different bounding curves around different tube-ends. According to the  \emph{Poincar\'e-Cardan integral invariant} \cite{Rasband}, such a bounding curve is arbitrary, so, one can choose the initial conditions to make it to lie entirely in phase space such that $\textbf{d}t=0$. In fact, such initial conditions read $A=B,\ \alpha_1=0, \alpha_2=-\pi/2$ and lead to $\rho=A=B=\sqrt {c_0}$ and $\dot\rho=0$ in Eqs. (11) and (12), which are equivalent to $\textbf{d}t=0$ in Eq. (15). This means that the differential 1-form $\omega_{gk}^1=p_k^c\textbf{d}x_k^c$ and the canonical 2-form $\omega_{gk}^2 =\gamma_k=\textbf{d}\omega_{gk}^1 =\textbf{d}p_k^c \wedge\textbf{d}x_k^c$ do not contain the quantum number $n_k$ in the considered case. The line integral in Eq. (15) is nonintegrable with respect to $x_k^c$ but is integrable with respect to $t$ for the time-dependent Hamiltonian (10) from which $p_k^c$ cannot be expressed as the function of a single variable $x_k^c$.

The application of state (11) with $\dot\rho=0$ to the definition formula (3) of AA geometric phase $\beta_{Ak}(t)$, we have $\tilde{\Theta}(x,t)=b^{\prime\prime}(t)x_k$ and $d\beta_{Ak}(t)=-\dot b^{\prime\prime} x_k^c dt=-x_k^c d p_k^c$ which corresponds to the differential forms $\omega^{1}_{Ak}=-x_k^c\textbf{d}p_k^c$ and $\omega^{2}_{Ak} =\textbf{d}\omega^{1}_{Ak}=-\textbf{d}x_k^c\wedge\textbf{d}p_k^c=\textbf{d}p_k^c\wedge\textbf{d}x_k^c =\gamma_k$. Thus we evidence the above-mentioned formula $\textbf{d}F=\omega_{gk}^1-\omega^{1}_{Ak}=p_k^c \textbf{d}x_k^c+x_k^c\textbf{d}p_k^c=\textbf{d}(p_k^c x_k^c)$ with $F(t)=p_k^c(t) x_k^c(t)$ being a periodic function obeying $F(\tau)-F(0)=0$. By using $\dot\rho=0$ and the Stokes's theorem to Eq. (15), we get
\begin{eqnarray}
\beta_{gk}^{C_k}= \oint_{C_k} p_k^c\,\textbf{d}x_k^c=\int_{S_k}\textbf{d}p_k^c \wedge\textbf{d}x_k^c=\int_{S_k}\gamma_k=\beta_{Ak}^{C_k},\ \
\end{eqnarray}
where $S_k$ is the area encircled by the curve $C_k$ and $\gamma_k=\textbf{d}p_k^c \wedge\textbf{d}x_k^c$ the canonical 2-form.
Notice that a canonical coordinate transformation $(p_k^c,x_k^c)\to( P_k^c,X_k^c)$ preserves the canonical 2-form as $\gamma_k=\textbf{d}P_k^c \wedge\textbf{d}X_k^c$. This canonical transformation may be an infinitesimal time evolution starting from $(p_k^c,x_k^c)$. Applying these to Eq. (16) gets the famous \emph{Poincar\'e integral invariant} \cite{Rasband}
\begin{eqnarray}
\beta_{gk}^{C_k}= \oint_{C_k} p_k^c\,\textbf{d}x_k^c=\int_{S_k}\gamma_k = \oint_{C_k} P_k^c\,\textbf{d}X_k^c.
\end{eqnarray}
It clearly exhibits that $\beta_{gk}^{C_k}$ is geometric in nature, i.e., it is independent of coordinate system. The requantization based on the generalized geometric phase (17) for the time-independent system (10) with $\mathscr {E}_k=0$ can be naturally related to \emph{the Bohr-Sommerfeld quantization}. By rewriting $(p_k^c,x_k^c)=(\xi_k,\xi_{3+k})$ for $k=1,2,3$, we get the total canonical 2-form as \cite{Rasband} $\gamma=\sum_k \gamma_k=\sum_{\alpha \beta}\frac 1 2 \gamma_{\alpha \beta}\textbf{d}\xi_{\alpha} \wedge\textbf{d}\xi_{\beta}$, where $\gamma_{\alpha \beta}$ denotes the elements of the orthogonal and antisymmetric matrix
$(\gamma_{\alpha \beta})=\left(\begin{array}{c}
  0\ \ \ \ I \\ -I\ \ \ 0
\end{array}\right)$ with $I$ the $3\times 3$ identify matrix, which corresponds to the \emph{Berry-curvature tensor}.

For simplicity, \textbf{hereafter we consider only the constant $\rho$ case} for the initial constants $\sqrt {c_0}=A=B=\rho,\ \alpha_1=0, \alpha_2=-\pi/2$ in Eqs. (11) and (12), unless otherwise specified. Substitution of these constants into Eqs. (12) and (13) gives $\varphi_1=A \sin t,\ \varphi_2=A \cos t,\ \theta=t$ and \cite{Lu2006}
\begin{eqnarray}
x_k^c&=&b^{\prime}(t)=-\frac{\mathscr {E}_k^1\cos(\Omega t)}{1-\Omega^2}+b_0^{\prime}\sin t+b_0^{\prime\prime}\cos t-\mathscr {E}_k^0, \nonumber\\
p_k^c&=&b^{\prime\prime}(t)=\dot b^{\prime}=\frac{\Omega\mathscr {E}_k^1\sin(\Omega t)}{1-\Omega^2}+b_0^{\prime}\cos t-b_0^{\prime\prime}\sin t. \ \ \ \ \ \
\end{eqnarray}
By observing Eq. (18) we know that the canonical variables $(p_k^c,x_k^c)$ describe the superpositions of the oscillations with trap frequency $\omega=1$ and that with driving frequency $\Omega$. Amplitudes of the former depend on initial constants $b_0^{\prime}, b_0^{\prime\prime}$, and amplitude of the latter is controlled by the field strength $\mathscr {E}_k^1$ and $\mathscr {E}_k^0$. The initial constants can be determined by the center position $x_k^c(0)\propto b_0^{\prime\prime}$ of the initial probability wave-packet and its rate of change $p_k^c(0)\propto b_0^{\prime}$, and these can be experimentally adjusted through the external fields, for example, the state-dependent forces \cite{Leibfried2003}. The rational-number ratio of driving frequency to trap frequency is associated with the periodic motion of wave packets and cyclic evolution of the state. The irrational frequency ratio corresponds to the quasi-periodic motion and a different kind of noncyclic evolutions. The ratio $\Omega/\omega=1$ means the resonance that results in $(p_k^c\to\infty,\ x_k^c\to\infty)$. \emph{A complete solution $\psi(x,t)$ is associated with $b^{\prime}_0\ne 0$ and/or $b^{\prime\prime}_0\ne 0$}. One of the special solution corresponds to $b^{\prime}_0= 0$ and $b^{\prime\prime}_0=0$. Substituting Eq. (18) and $\theta=t$ into Eq. (11) exhibits that the complete solution depends on time through the canonical variables $[p_k^c(t),x_k^c(t)]$ except for the linear phase function $f(t)$ of time.

\begin{figure}[htp]
\includegraphics[height=1.53in,width=1.7in]{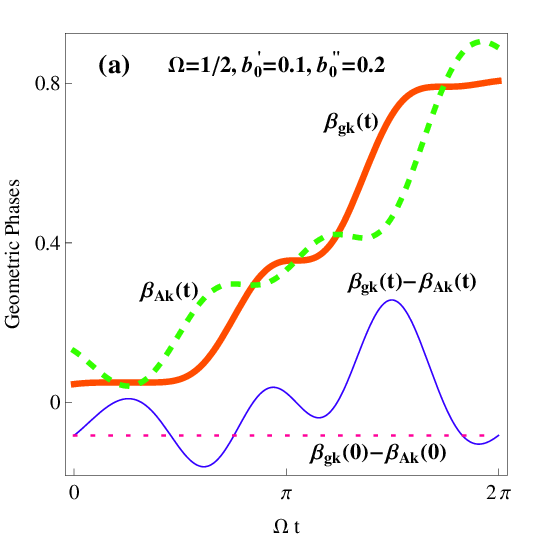}
\includegraphics[height=1.52in,width=1.65in]{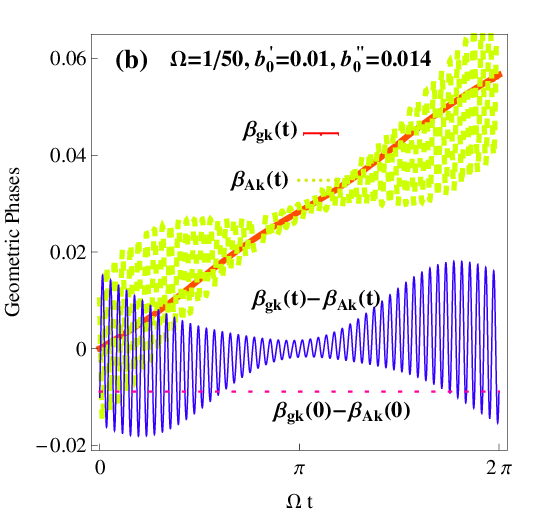}
\includegraphics[height=1.53in,width=1.7in]{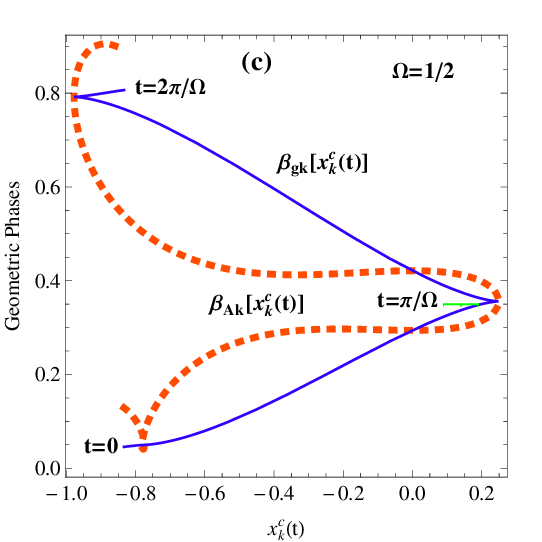}
\includegraphics[height=1.52in,width=1.65in]{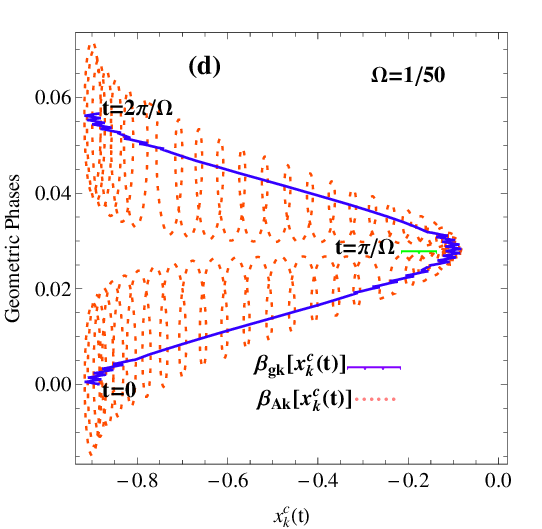}
\caption{(Color online) Plots showing the time evolutions of the geometric phases $\beta_{gk}(t)$ and $\beta_{Ak}(t)$ for the system parameters and initial constants $\mathscr {E}_k^0=0.5,\mathscr {E}_k^1=0.4$, and (a, c) $\Omega=0.5, b_0^{\prime}=0.1, b_0^{\prime\prime}=0.2$, (b, d) $\Omega=0.02, b_0^{\prime}=0.01, b_0^{\prime\prime}=0.014$. The thick solid and the thick dashed curves describe, respectively, $\beta_{gk}$ and $\beta_{Ak}$ as the functions of time in (a, b) and as the functions of $x_k^c(t )$ in (c, d). The thin solid and dashed curves indicate the period $\tau=2\pi/\Omega$ of $\beta_{gk}(t)-\beta_{Ak}(t)$ in Figs. 1(a) and (b). The solid curves denote the generalized geometric phases $\beta_{gk}$, and the dashed curves represent the AA geometric phase $\beta_{Ak}$ in 1(c), 1(d). All the quantities plotted in the figures of this paper are dimensionless.}
\end{figure}

We notice that the complete solution (11) just is \textbf{an exact adiabatic-state under some adiabatic conditions, not an adiabatic-approximate state}. Employing Eq. (18), the adiabatic conditions can be written as
\begin{eqnarray}
\Omega\ll 1,\ |b_0^{\prime}|\ll 1,\ |b_0^{\prime\prime}|\ll 1,
\end{eqnarray}
which leads the state (11) to slow evolution. The driving frequency and the trap one can be controlled individually. The experimental adjustments to initial constants can prepare the cyclic initial states, while the noncyclic evolution of the considered system depends on selection of the driving frequency. Inserting Eq. (19) into Eq. (18) results in $x_k^c(t)\approx -\mathscr {E}_k(t),\ |p_k^c(t)|\ll 1$. Thus for the quasiparticle coordinate $x_k=x_k^c(t)$ of the wave-packets, the Berry-like connection from Eq. (17) reads $\langle p_k \rangle=-i\langle \partial_{x_k}\rangle$ which approximately equates to the Berry connection $i\langle \partial_{R}\rangle$ \cite{XiaoD,Zhang2023} for $R(t)=\mathscr {E}_k(t)$.

Applying Eq. (18) to Eqs. (14) and (15) with $\dot\rho=0$, by performing a simple integral we can immediately arrive at the explicit expressions of $\beta_{gk}(t)$. We now employ the Mathematica procedure to plot time evolution curves of the generalized geometric phase $\beta_{gk}(t)$, as shown in Fig. 1. As a comparison, time evolution of the AA geometric phase
$\beta_{Ak}(t)=-\int x_k^c\dot b^{\prime\prime} dt$ is shown in the same figure. Clearly, $\beta_{gk}(t)$ is independent of the electrostatic field intensity $\mathscr {E}_k^0$, but $\beta_{Ak}(t)$ is not. In Figs. 1(a) and 1(b) we observe that the function $F(t)=\beta_g(t)-\beta_A(t)$ is a periodic function obeying $F(\tau)=F(0)$ with $\tau=2\pi/\Omega$. Any geometric phase increases single-valued, aperiodic and undulating with lager average values for the nonadiabatic cases in Figs. 1(a) and 1(c), and with smaller average values for the adiabatic case in Figs. 1(b) and 1(d). Applications of the adiabatic conditions (19) to Figs. 1 (b) and 1(d) also makes the curve ranges of geometric phases become smaller compared to that of the nonadiabatic cases. Although the time-dependent geometric phase cannot be written as an analytic function of the field parameter $\mathscr {E}_k(t)$ \cite{Berry1984} or the variable $x_k^c(t)$, we use the command ``ParametricPlot" of the Mathematica to numerically get the curves of the geometric phases versus $x_k^c(t)$, as shown in Figs. 1(c) and 1(d). For the cyclic evolution, we select appropriate frequency ratios to make the period of $x_k^c(t)$ same with that of $\mathscr {E}_k(t)$. In Figs. 1(c) and 1(d) we show the geometric phases $\beta_{gk}$ and $\beta_{Ak}$ as functions of $x_k^c(t )$. Obviously, the geometric phases are the monotone-increasing functions of $x_k^c(t)$ over half an external field period $\pi/\Omega$, and the multivalued functions of $x_k^c(t)$ for $t>\pi/\Omega$. Their derivatives respect to $x_k^c(t)$ are infinite at the points of the curve cusps corresponding to $t=0, \pi/\Omega, 2\pi/\Omega$, reflecting the non-integrability of the geometric phases. In the cyclic cases, $x_k^c(t)$ is a periodic function obeying $x_k^c(0)=x_k^c(2\pi/\Omega)$. Time evolutions of the geometric phases from $x_k^c(0)$ to $x_k^c(2\pi/\Omega)$ can be corresponded to a loop integral in the parameter space, relying only on the topological properties of the loop and not on the details of the evolution rate along the loop. Such a topological property makes that the geometric phase gate changes only the phase of the physical qubits so offer potential practical advantages \cite{Leibfried2003}. Differing from the nonadiabatic case of Figs. 1(a) and 1(c), in the adiabatic case of Figs. 1(b) and 1(d), $\beta_{Ak}(t)$ rapidly oscillates with changing $x_k^c(t)$.

\begin{figure}[htp]
\includegraphics[height=1.53in,width=1.65in]{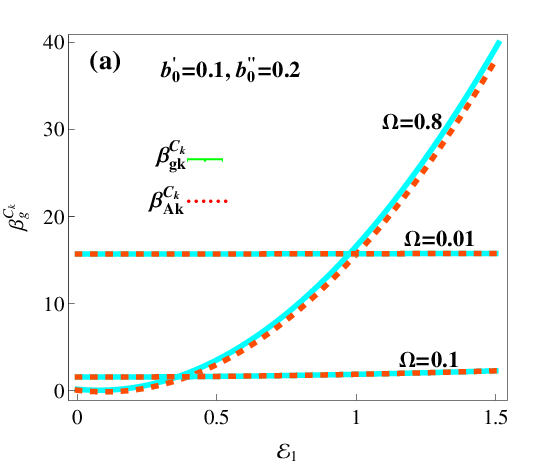}
\includegraphics[height=1.52in,width=1.65in]{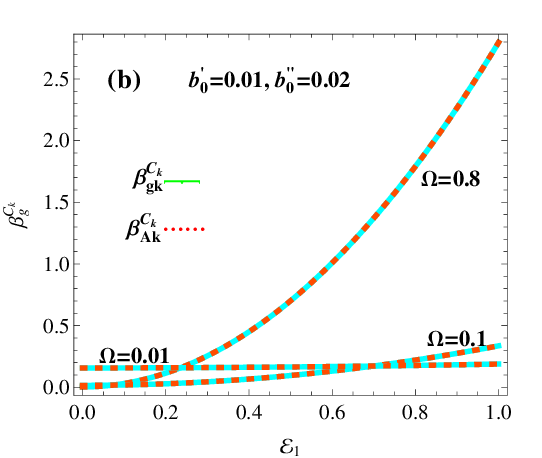}
\includegraphics[height=1.53in,width=1.65in]{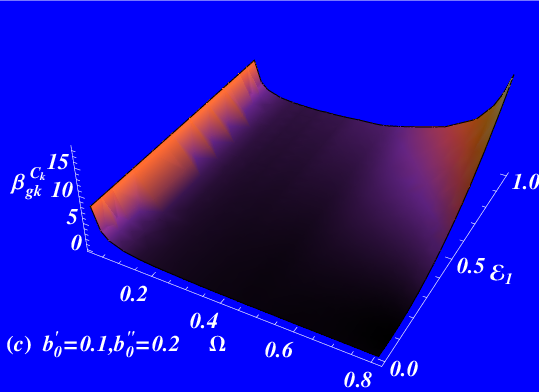}
\includegraphics[height=1.52in,width=1.65in]{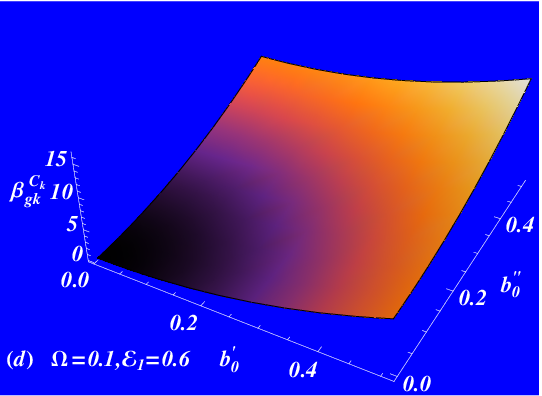}
\caption{(Color online) Plots of the path-dependent geometric phases $\beta_{gk}^{C_k}$ versus the system parameters and initial constants. The figures 2(a) and 2(b) display the evolutions of $\beta_{gk}^{C_k}$ with $\mathscr {E}_k^1$ for $\mathscr {E}_k^0=0.5, \Omega=0.01, 0.1, 0.8$, and 2(a) $b_0^{\prime}=0.1, b_0^{\prime\prime}=0.2$; 2(b) $b_0^{\prime}=0.01, b_0^{\prime\prime}=0.02$. The solid curves denote the generalized geometric phase $\beta_{gk}^{C_k}$, and the dashed curves represent the AA geometric phase $\beta_{Ak}^{C_k}$ which show good agreement between the both. The 3D plots in Figs. 2(c) and  2(d) describe, respectively, the $\beta_{gk}^{C_k}$ as function of the driving parameters $(\Omega, \mathscr {E}_k^1)$ for $b_0^{\prime}=0.1, b_0^{\prime\prime}=0.2, \mathscr {E}_k^0=0.5$, and as function of the initial constants $(b_0^{\prime}, b_0^{\prime\prime})$ for $\Omega=0.1, \mathscr {E}_k^1=0.6, \mathscr {E}_k^0=0.5$.}
\end{figure}

Given the explicit expressions of $\beta_{gk}(t)$ and $\beta_{Ak}(t)$, we can easily calculate path-dependent geometric phases $\beta_{gk}^{C_k} =\beta_{gk}(\tau)-\beta_{gk}(0)$ and $\beta_{Ak}^{C^A_k}=\beta_{Ak}(\tau)-\beta_{Ak}(0)$. They are functions of the system parameters $(\Omega, \mathscr {E}_k^0,\mathscr {E}_k^1)$ and initial constants $(b_0^{\prime},b_0^{\prime\prime})$, which are useful for investigating effects of these parameters and constants on the generalized geometric phase. In Figs. 2(a) and 2(b), we illustrate the curves $\beta_{gk}^{C_k}$ versus $\mathscr {E}_k^1$ for three $\Omega$ values and two sets of $b_0^{\prime}, b_0^{\prime\prime}$ values. We can see that as the increase of $\mathscr {E}_k^1$ the geometric phases monotonously increase, and the bigger $\Omega$ value corresponds to lower starting point and greater growth rate. While bigger initial constants are associated with bigger values of the geometric phase. The coincidence dashed-curves of $\beta_{Ak}^{C_k}$ mean the agreement between $\beta_{gk}^{C_k}$ and the AA geometric phase. In Fig. 2(c) with fixed $b_0^{\prime}, b_0^{\prime\prime}$ values, the surfaces shows that for the driving frequency $\Omega\ll 1$ and any strength $\mathscr {E}_k^1$ the geometric phase $\beta_{gk}^{C_k}$ rapidly increases, because of the time-cumulative effect for the evolution period $\tau \gg 1$. While the near resonance effect for the bigger $\Omega$ and $\beta_{gk}^{C_k}$ values appear only in the case of greater strength values. In Fig. 2(d) with fixed driving parameter values, the 3D plot exhibits that the geometric phase increases with the two initial constants simultaneously increasing.

\begin{figure}[htp]
\includegraphics[height=1.53in,width=1.65in]{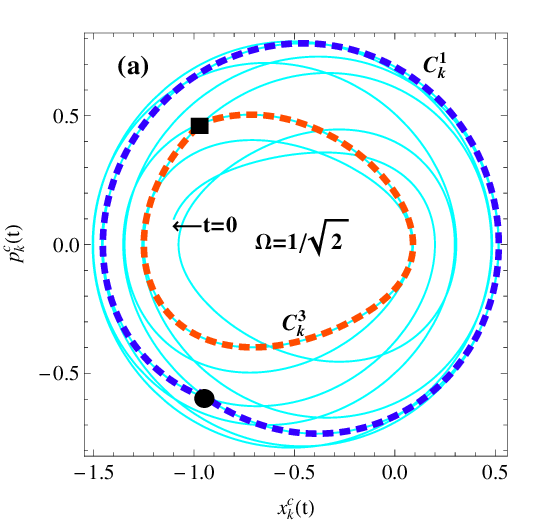}
\includegraphics[height=1.52in,width=1.65in]{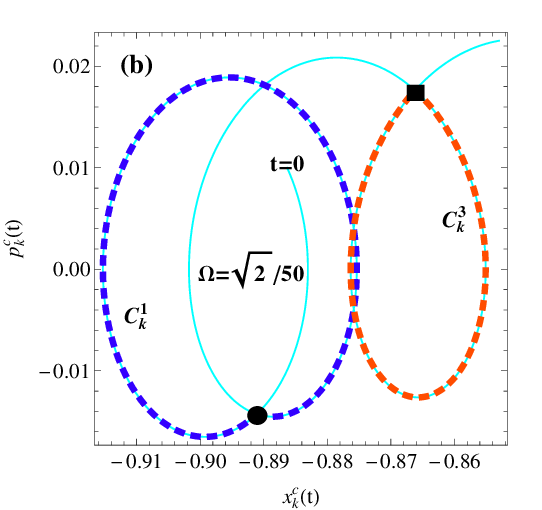}
\includegraphics[height=1.53in,width=1.65in]{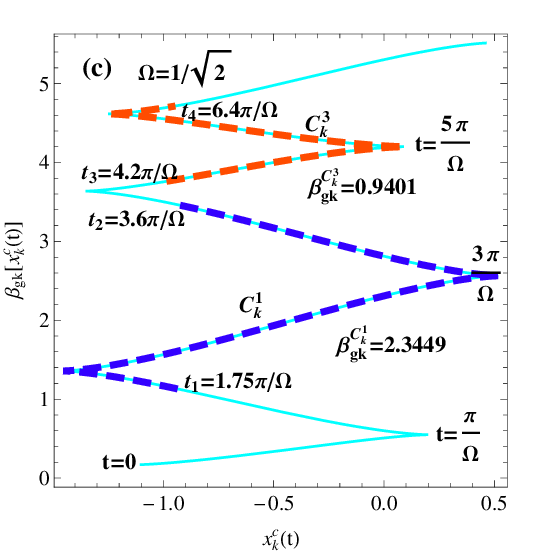}
\includegraphics[height=1.52in,width=1.65in]{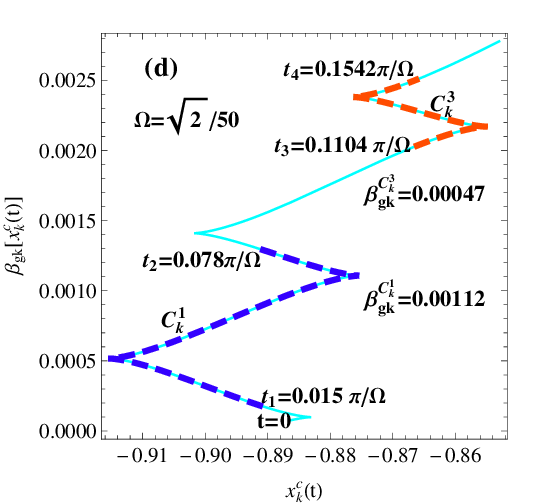}
\caption{(Color online) Plots of the orbits $p_k^c$ vs $x_k^c$ in semiclassical phase space and the generalized geometric phases $\beta_{gk}[x_k^c(t)]$ for the original noncyclic cases with $\mathscr {E}_k^0=0.5, \mathscr {E}_k^1=0.4$ and (a, c) the nonadiabatic case with $\Omega=1/\sqrt 2, b_0^{\prime}=0.1, b_0^{\prime\prime}=0.2$; (b, d) the adiabatic case with $\Omega=\sqrt 2/50, b_0^{\prime}=0.01, b_0^{\prime\prime}=0.014$. The solid curves denote the open orbits starting from $t=0$ in Figs. 3(a) and 3(b) and the corresponding geometric phases $\beta_{gk}[x_k^c(t)]$ in Figs. 3(c) and 3(d). The dashed curves describe the closed orbits $C_k^l$ and the corresponding geometric phases in time intervals $t\in [t_l, t_{l+1}]$ for $l=1$ and $3$ labeled by the thick dots and squares, respectively.}
\end{figure}

We notice that in Fig. 2(c) the continuously varying $\Omega$ values include some irrational numbers which are related to the noncyclic evolutions and the open orbits. According to Eqs. (18) and (19) we plot several orbits $p_k^c$ vs $x_k^c$ of phase space for the noncyclic cases with or without the adiabatic conditions, respectively in Figs. 3(a) and 3(b). Here the trajectories starting from $t=0$ cannot turn bach to the initial phase points that means the aperiodicity and noncyclic evolution, so the path-dependent geometric phases of Eqs. (15) and (16) cannot be defined in the time interval $t\in [0,\tau]$. Thus we have to seek other discrete close-loops of semiclassical phase space in other time intervals  $t\in [t_l, t_{l+1}]$, in which $p_k^c(t)$ and $x_k^c(t)$ continuously evolute and obey $[p_k^c(t_l),x_k^c(t_l)] =[p_k^c(t_{l+1}),x_k^c(t_{l+1})]$ for the odd numbers $l=1, 3, 5,\cdots$. We express such closed loops by $C_k^l$ which are associated with the path-dependent geometric phase $\beta_{gk}^{C_k^l} =\beta_{gk}(t_{l+1})-\beta_{gk}(t_{l})$ and the quasi-cyclic states $\psi(x,t_{l+1})=\psi(x,t_l)e^{i[f(t_{l+1})-f(t_l)]}$. Here we have $\Delta t_l=t_{l+1}-t_{l}\ll \tau$ for the adiabatic case with $\tau\gg 1$, the closed curves $C_k^l$ can make the adiabatic geometric quantum computation to decrease the gate operation time. In Figs. 3(c) and 3(d), we show $\beta_{gk}$ as functions of $x_k^c$ and the time intervals forming the closed loops $C_k^l$ for $l=1, 3$, respectively, for the nonadiabatic and the adiabatic cases. The corresponding path-dependent geometric phases are given as $\beta_{gk}^{C_k^l}$. Clearly, the generalized geometric phases increase with time and the nonadiabatic geometric phases in 3(c) are much greater than the adiabatic geometric phases in 3(d). The evolution times along the closed loops $C_k^l$ in Figs. 3(d) read $(\Delta t_1=t_{2}-t_{1}=0.063\pi/\Omega, \Delta t_3=t_{4}-t_{3}=0.0438\pi/\Omega)$ which are much less than $\tau=2\pi/\Omega$. The results can be useful in the adiabatic geometric quantum computation.

In conclusion, we have suggested a natural definition of the generalized geometric phase $\beta_g$ for an arbitrary exact quantum state by dividing the expected quantum phase into a sum of the geometric and the dynamical phases except for a constant. We get an unusual expression of the $\beta_g$ with evident gauge invariance, and demonstrate that it can play a role of known geometric phases and shows some new features and applicability. The $\beta_g$ gives the physical meaning to the expected quantum phase through its observable effects \cite{AharonovAnandan1987} and important applications \cite{XiaoD,Zhang2023,Gao2026,LiuXY}.
Applying the calculational expression of $\beta_g$ to an ac driven charged particle system reveals the close analogies to differential geometry, including the direct connections with the Poincar\'e integral invariant and the canonical differential forms. The different local properties from the Aharonov-Anandan's geometric phase and their same globality in parameter space are illustrated numerically, visually elucidating the manipulation roles of driving parameters and initial constants to the cyclic and noncyclic evolutions. Under the adiabatic conditions, the exact $\beta_g$ leads to an adiabatic approximate geometric phase highly consistent with the Berry phase. For the noncyclic evolution of the exact states, we show the existence of discrete path-dependent geometric phases in the semiclassical phase space.

There are some new possible applications of the generalized geometric phase. For example, in spin dynamics the Berry connection play an explicit role \cite{XiaoD}. Differing from the previous definition, our Berry-like connection is associated with the space derivative of quantum phase such that can be directly related to the spin-orbit interaction for some spin-orbit coupled electron systems, where the spin-orbit coupling strength may appear in the space-dependent phases \cite{RLi2013,KuoHai}. Another example is that for the noncyclic evolution of Eq. (11), we have illustrated the different discrete close-paths in semiclassical phase space with shorter surround time. Applications of the corresponding geometric phase may enable faster geometric phase gate implementation and lesser influence of the environment. Our results highlight the method based on exact states to give the expected quantum phase and the generalized geometric phase physical meaning. The method can be directly employed to arbitrary precisely solvable quantum systems and extended to not precisely solvable ones, by using a set of eigenfunctions as a complete orthogonal basic vector in Hilbert space to expand the quantum states.

\textbf{Acknowledgements} This work was supported by the NNSF of China under Grant Nos. 12375012 and 12247105, the Hunan Provincial Major Sci-Tech Program under Grant Nos. 2023zk1010 and XJ2302001, and the Scientific Research Fund of Hunan Provincial Education Department of China under Grant No. 22A0032.

\end{document}